\documentclass[a4paper,nofootinbib,twocolumn,english]{revtex4}

\usepackage[T1]{fontenc}
\usepackage[utf8]{inputenc}
\usepackage[english]{babel}
\usepackage{graphicx}

\newcommand{\kF}{k_F}
\newcommand{\kTF}{k_{\rm TF}}

\newcommand{\Om}{\Omega_s}
\newcommand{\bq}{{\bf q}}
\newcommand{\bG}{{\bf G}}
\newcommand{\bQ}{{\bf Q}}
\newcommand{\bk}{{\bf k}}
\newcommand{\bR}{{\bf R}}
\newcommand{\rs}{{r_s}}
\newcommand{\omE}{\omega_E}

\begin{document}

\title{High-Temperature Superconductivity -- A Change of Theoretical Milestones}

\author{M.V. Sadovskii}

\affiliation{Institute of Electrophysics, Ural Branch of the Russian Academy of
Sciences, Ekaterinburg 620016, Russia\\
E-mail: sadovski@iep.uran.ru}

\begin{abstract}
We present a brief review of changing ideas in the theory of high-temperature
superconductivity. Record values of the superconducting transition temperature
$T_c$ achieved in a number of metal hydrides under high pressure have clearly
demonstrated the potential of the electron--phonon mechanism of Cooper
pairing and the possibility of achieving superconductivity at room temperature.
As a model of superconductivity in metallic hydrogen, we consider the
simplest jellium model, which is analyzed within the dielectric
formalism of Kirzhnits, Maksimov, and Khomskii. The attainable transition
temperatures in this model turn out to be extremely low. We also analyze the
simple jellium model with a crystal lattice of ions (protons), leading to much
larger values of $T_c$. This emphasizes the role of the crystal structure and
other elements that form the structure of real hydrides and probably play a
decisive role in realizing the very-strong-coupling regime of Eliashberg theory.
\end{abstract}


\maketitle

\tableofcontents

\section{Introduction}

The idea of high-temperature superconductivity, put forward in the mid-1960s
by Little and Ginzburg, remained for a long time a matter of theoretical
speculation. The principal mechanism of Cooper pairing was usually taken to be the
``excitonic'' (electronic) mechanism \cite{GK}. These ideas were by no means
universally accepted. For example, the paper by Anderson and Cohen \cite{AndCoh}
became widely known; it presented rather elegant arguments that seemed to show
quite convincingly that the characteristic scale of attainable values of $T_c$,
due to the electron--phonon and other similar mechanisms (including the
``excitonic'' mechanism), based on the exchange of boson-like excitations in
metals, was at best a few tens of kelvin. This paper
was immediately subjected to serious criticism in works
\cite{GK,K2}, which showed that no such restrictions exist in reality.
Nevertheless, the Cohen--Anderson viewpoint became popular in the physics
community (Anderson himself, unlike Cohen, continued to
adhere to the position expressed in \cite{AndCoh} until the end of his life),
so that by the time high-temperature superconductivity was discovered in the
cuprates (1986--1987), the almost universal belief was that the ``ordinary''
electron -- phonon mechanism could not produce values of $T_c$ above 30--40 K.
Nor are there any known examples of the realization of the ``excitonic'' pairing
mechanism to this day.
Thus, following the discovery of superconductivity in the cuprates, a genuine
``race'' began to develop new (sometimes rather exotic) theoretical models and
mechanisms of superconductivity that could explain their high values of
$T_c$. We note at once that superconductivity in the cuprates lies beyond the
scope of this work.
In these materials, a nonphonon pairing mechanism
(most likely antiferromagnetic fluctuations) probably does dominate.
Thus, the discovery \cite{H3S} of superconductivity with a critical temperature
reaching $T_c=203$ K over the pressure range 100--250 GPa (in diamond
anvil cells) in H$_3$S radically changed theoretical views on the
general problem of high-temperature superconductivity and triggered a stream of
experimental studies of high-temperature superconductivity in
hydrides at megabar pressures (see reviews \cite{Er,ErD,ErPR}).
From the outset it was clear that these record values of $T_c$ were produced by
the conventional electron--phonon interaction in the regime of sufficiently strong
electron--phonon coupling \cite{Grk-Krs,WPick,Ash}. Moreover, detailed
calculations for a number of rare-earth metal hydrides under pressure \cite{Ash}
immediately led to predictions of a considerable number of analogous systems
with record values of $T_c$. In several cases these predictions received
brilliant experimental confirmation; in particular, record values
of $T_c=220$--260 K were achieved in systems such as LaH$_{10}$, YH$_6$,
(La,Y)H$_{6,10}$, YH$_9$, and others (see reviews \cite{Pud_1,Pud_2}).
A new milestone may recently have been reached: Ref. \cite{RT} reported
superconductivity with $T_c=298$ K (i.e., about
$+25^\circ$C) in the La--Sc--H system (LaSc$_2$H$_{24}$) over the pressure range
195--266 GPa.
The fundamental significance of these studies is, above all, that they clearly
demonstrate the absence of substantial restrictions on $T_c$ within the
electron--phonon mechanism of Cooper pairing, of the kind predicted
in \cite{AndCoh}. Accordingly, the question of an upper bound on the values of
$T_c$ that can be achieved
by this and other pairing mechanisms has become even more pressing.

In this work we consider a number of questions directly related to this
problem. In some respects, it is a direct continuation of the author's review
\cite{Sad_OFN}, published several years ago.

\section{The Jellium Model and Superconductivity of Metallic Hydrogen}

Research on superconductivity in hydrides was, in fact,
stimulated by the longstanding theoretical prediction of the possibility of
high-temperature superconductivity in metallic hydrogen and its
compounds \cite{A1,A2}. Direct static experiments on
metallic hydrogen have not yet been performed (and it is not known whether they
will be feasible under terrestrial conditions). From a theoretical point of
view, it is clear that metallic hydrogen would seem to be the simplest
conceivable condensed matter system for theoretical analysis. It consists only
of protons and electrons; unlike heavier elements, a proton has no inner-shell
electrons, and the interaction between electrons and protons reduces to a simple
Coulomb interaction. Nevertheless, despite all the successes of modern
condensed-matter theory, it turns out that we know very little about
the possible superconductivity of this system.

The simplest model of metallic hydrogen may be the so-called
jellium model, which is simply a uniform gas (or, at strong
coupling, a liquid) consisting of protons and electrons. The jellium model, as
the simplest plasma model of a metal consisting of electrons and ions, was
introduced into physics in the mid-1950s.
It was first applied to the analysis of superconductivity shortly after the
discovery of BCS theory, in the paper by Pines \cite{Pin_58}. It became widely
known after the publication of de Gennes's famous book \cite{DG}. A considerable
number of works on superconductivity in this model have appeared over the years
\cite{GK,GK1,K1}.
In particular, several papers produced estimates of rather high values of
$T_c$, which might presumably be attained in astrophysical
objects (white dwarfs and pulsars) and in hydrides \cite{GK1,K1,A1,A2}.
These optimistic estimates were based mainly on the high values of the
proton plasma frequency, which plays the role of the maximum phonon frequency
here.

\subsection{The Kirzhnits--Maksimov--Khomskii Dielectric Formalism}
\label{sec:jellium}

It is rather surprising that, until quite recently, all estimates of $T_c$ were
made at a largely qualitative level and yielded a wide spread of values.
In fact, the first attempt at a consistent quantitative analysis of $T_c$
in the jellium model was made in the recent work by van der Marel and Berthod
\cite{VdM}, who solved this problem using the general
expression for the dynamically screened Coulomb interaction as the
kernel of the BCS integral equation. The problem of using the general
dielectric formalism in the theory of superconductivity had been analyzed
in general form more than 50 years earlier in the remarkable work of Kirzhnits,
Maksimov, and Khomskii (KMK) \cite{KMK}, in which weak-coupling BCS theory was
specifically reformulated to take into account the most general form of the
dynamically screened Coulomb interaction, expressed in terms of the general
dielectric function
$\varepsilon({\bf q},\omega)$:
\begin{equation}
V(q,\omega)=\frac{4\pi e^2}{q^2\varepsilon(q,\omega)}.
\label{Coul_scr}
\end{equation}
which describes the most general form of the interaction
in solids, including possible mechanisms of Cooper pairing. This approach was
also used in \cite{AndCoh}, albeit with substantial
simplifications that were criticized in \cite{K2,KDM} for neglecting general
properties (inequalities) of the dielectric function, which led the authors to
impose excessively strong restrictions on the value of $T_c$.
In the main part of \cite{VdM}, an overly simplified approach was also used
in the analysis of the jellium model, leading to incorrect results.
In fact, the KMK formalism is ideally suited to the study of $T_c$ in the
jellium model.
The corresponding calculations were carried out in \cite{Sad_26},
and the following discussion is based on those results.
The standard expression for the dielectric function in the jellium model of
metallic hydrogen can be written as follows \cite{DG}:
\begin{equation}
\varepsilon(q,\omega)=1+\frac{k_{TF}^2}{q^2}-\frac{\omega_0^2}{\omega^2}.
\label{jell_eps}
\end{equation}
where the electronic contribution is represented by the usual static Thomas--
Fermi expression ($k_{TF}$ is the inverse screening length), which follows from
the RPA approximation, while the ionic (proton) contribution is taken
in the plasma limit: electrons are assumed to be fast and protons slow.
In the remainder of this section we use atomic units\footnote{All energies
are measured in Hartrees, ${\rm Hr}=mc^2\alpha^2=315775.0$ K $\approx 27$ eV,
where $\alpha=e^2/\hbar c$ is the fine-structure constant.
All lengths are measured in Bohr radii, $a_0=\hbar/mc\alpha$.
}
with $\hbar=e=m=1$, so that
the ionic plasma frequency is written as:
\begin{equation}
\omega_0=\sqrt{\frac{3}{Mr_s^3}}.
\label{ion_plasma}
\end{equation}
where $r_s$ is the dimensionless Wigner--Seitz parameter, which determines the
mean interelectron distance in units of the Bohr radius (the electron
density is simply $n=3/(4\pi r_s^3)$). The ratio of the proton and electron masses
\begin{equation}
M=\frac{m_p}{m}\approx1836.
\label{p_mass}
\end{equation}
The spectrum of collective oscillations in this model is determined by the
equation
\begin{equation}
\varepsilon(q,\Omega_q)=0.
\label{eps_zero}
\end{equation}
which gives
\begin{equation}
\Omega_q=\omega_0\frac{q}{\sqrt{q^2+k_{TF}^2}}.
\label{spectr_collect}
\end{equation}
At small momenta, $q\ll k_{TF}$, we therefore obtain acoustic behavior:
$\Omega_q\sim q$.
At large momenta, $q\gg k_{TF}$, the oscillation frequency saturates:
$\Omega_q\to \omega_0$.
Thus, in the jellium model we have an ``ab initio'' mechanism for the emergence
of sound (phonons) due to the screening of the Coulomb interaction --
the only fundamental interaction in this system. In fact,
the same mechanism operates in all solids; there are no interactions
other than Coulomb interactions in them. The difference is that, for real solids,
this is much more difficult to demonstrate.
\begin{figure}
\includegraphics[clip=true,width=0.45\textwidth]{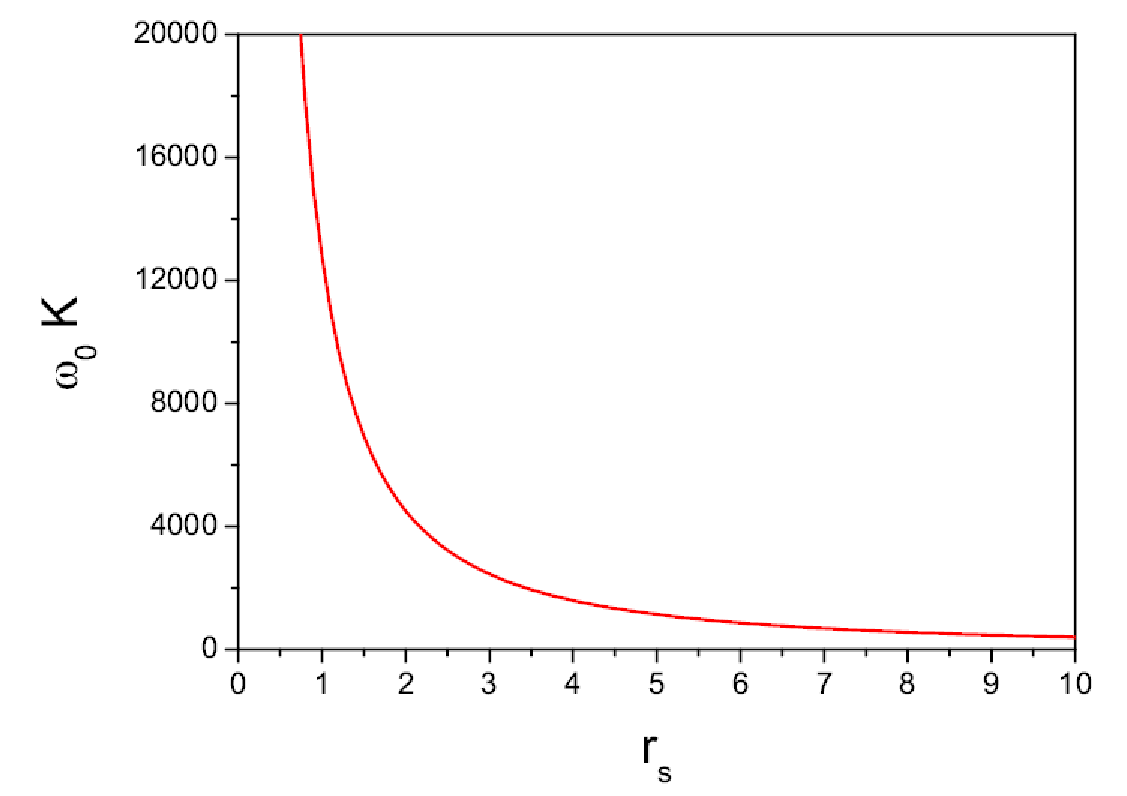}
\caption{Ionic plasma frequency $\omega_0$ in the jellium model as a function
of $r_s$;
it determines the upper cutoff of the phonon spectrum in this model.}
\label{omega_0_cutoff}
\end{figure}
Figure \ref{omega_0_cutoff} shows the dependence of the proton plasma frequency
on $r_s$. This frequency determines
the upper cutoff of the phonon spectrum and plays the role of the Debye frequency
in this model.
For most metals at normal pressure, $r_s\sim 2$--3; smaller values are
reached at high pressures. The smallest values of this parameter for
hydrogen are attained under inertial-confinement fusion and are 0.25--0.5,
corresponding to densities of approximately 20--170 ${\rm g/cm^3}$.

At normal pressure, solid molecular hydrogen has $r_s=3.1$ and a density of
approximately $0.086\ {\rm g/cm^3}$. In modern experiments on static
compression of hydrogen in diamond-anvil cells, at pressures from 350 to
450--500 GPa, the dimensionless Wigner--Seitz parameter
reaches values in the range $r_s\approx1.35$ to $r_s\approx1.25$.
As is evident from Fig. \ref{omega_0_cutoff}, at these densities the value of
$\omega_0$ can reach thousands of kelvin, which was the basic motivation for
the possible enhancement of $T_c$ in metallic hydrogen and hydrides at high
pressures, and even more so in astrophysical objects \cite{GK1,K1,A1,A2}.

\begin{figure}
\includegraphics[clip=true,width=0.52\textwidth]{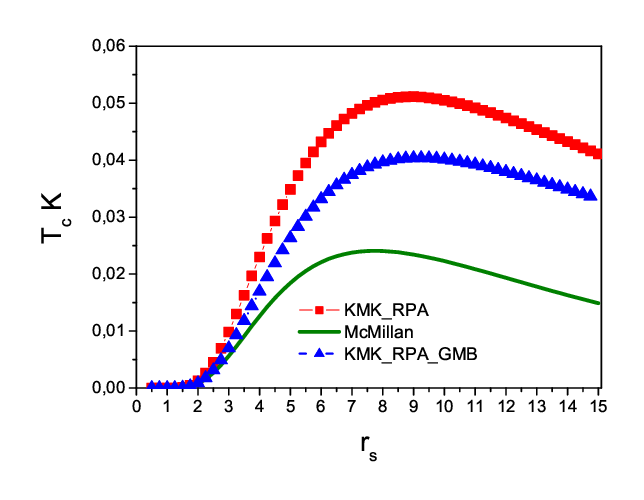}
\caption{Superconducting transition temperature $T_c$ in the jellium model
as a function of $r_s$. Red symbols: direct solution of the KMK integral equation;
blue symbols: the same calculation including the RPA mass renormalization;
green line: results obtained from the McMillan formula.}
\label{Tc(rs)}
\end{figure}

Static screening of the Coulomb interaction determines the potential
\begin{equation}
V_C(q)=\frac{4\pi}{q^2+k_{TF}^2}.
\label{TF_Coul_static}
\end{equation}
The dimensionless Coulomb coupling constant is defined as
\begin{equation}
\mu=N(0)\langle V_C(q)\rangle_{FS}.
\label{mu_const}
\end{equation}
where the average is taken over momentum transfers on the Fermi surface.
Evaluating the corresponding angular integrals, we obtain \cite{VdM}
\begin{equation}
\mu=\frac{1}{2\pi k_F}\ln\left(1+\frac{4k_F^2}{k_{TF}^2}\right).
\label{muF}
\end{equation}
Substituting the explicit expressions for $k_F$ and $k_{TF}$, we have:
\begin{equation}
\mu(r_s)=\frac{r_s}{12.06}\ln\left(1+\frac{6.03}{r_s}\right).
\label{mu_coef}
\end{equation}
The linearized equation for the ``gap'' in KMK theory, which determines $T_c$,
has the form \cite{KMK}:
\begin{equation}
\Phi(\xi)=-\int_{-\infty}^{\infty} d\xi' K(\xi,\xi')
\frac{\tanh(\xi'/2T)}{2\xi'} \Phi(\xi'),
\label{KMK_eq}
\end{equation}
where the integral kernel is
\begin{equation}
K(\xi,\xi')=\mu(\xi,\xi')- 2\int_0^\infty d\Omega\, \frac{\nu(\xi,\xi';\Omega)}
{\Omega+|\xi|+|\xi'|},
\label{kern}
\end{equation}
where $\mu(\xi,\xi')$ is the Coulomb (repulsive) contribution to the kernel;
to a good approximation, it can be replaced by its Fermi-surface average:
\begin{equation}
\mu(\xi,\xi')=N(0)\langle V_C(q)\rangle_{FS} =\mu.
\label{mu_kern}
\end{equation}
Here one must introduce the usual cutoff parameter at energies $\sim E_F$
(or of the order of the conduction-band width), which determines the maximum
energy in the integration over the electron energies $\xi$ and $\xi'$.
The remaining part of the kernel describes the effective attraction between
electrons associated with the exchange of ``phonons'' and is written as \cite{KMK}:
\begin{equation}
K_{\rm att}(\xi,\xi')=-2\int_0^\infty d\Omega,
\frac{\nu(\xi,\xi';\Omega)}
{\Omega+|\xi|+|\xi'|}.
\label{Kattr}
\end{equation}
where for $\nu(\xi,\xi';\Omega)$ one can likewise use the expression averaged
over the Fermi surface:
\begin{equation}
\nu=N(0)\left<
\frac{4\pi}{q^2}\rho(q,\Omega)\right>_{FS},
\end{equation}
which, in the KMK formalism, is expressed through the spectral density
$\rho(q,\Omega)$ of the inverse dielectric function:
\begin{equation}
\rho(q,\Omega)=-\frac{1}{\pi}\Im\frac{1}{\varepsilon(q,\Omega+i0)}.
\label{spd_eps}
\end{equation}
which, in the jellium model, reduces to
\begin{equation}
\rho(q,\Omega)=\frac12\Omega_q
\frac{q^2}{q^2+k_{TF}^2}\delta(\Omega-\Omega_q).
\label{spd_jellium}
\end{equation}
Substituting this expression into (\ref{Kattr}), we obtain:
\small
\begin{equation}
K_{\rm att}(\xi,\xi')=-4\pi N(0)
\left<
\frac{\Omega_q}
{(q^2+k_{TF}^2)(\Omega_q+|\xi|+|\xi'|)}
\right>_{FS}.
\label{K_att}
\end{equation}
\normalsize
The complete kernel then takes the form:
\small
\begin{eqnarray}
K(\xi,\xi')=N(0)\left<\frac{4\pi}{q^2+k_{TF}^2}\right>_{FS}-
\nonumber\\
-4\pi N(0)\left<\frac{\Omega_q}{(q^2+k_{TF}^2)(\Omega_q+|\xi|+|\xi'|)}
\right>_{FS},
\label{kernel}
\end{eqnarray}
\normalsize
It determines $T_c$ upon solving the KMK integral equation (\ref{KMK_eq}).
At low energies, $|\xi|,|\xi'|\ll\Omega_q$, we immediately obtain:
\begin{equation}
K_{\rm att}(0,0)\approx-4\pi N(0)
\left<\frac{1}{q^2+k_{TF}^2}\right>_{FS}
\equiv-\lambda.
\label{K_atr}
\end{equation}
which gives the usual BCS coupling constant $\lambda>0$
(the attraction enters the kernel with the minus sign).
Comparing (\ref{K_atr}) and (\ref{mu_const}), we see that:
\begin{equation}
\lambda=\mu.
\end{equation}
This is a well-known result for the jellium model \cite{VdM}.
In \cite{AndCoh}, it was assumed that this equality gives the maximum
possible value of $\lambda$ in any system, which led to strong
restrictions on $T_c$. This assumption was precisely what was criticized
in \cite{K2,KDM}, on the basis of an analysis of the general properties of
the dielectric function. For the jellium model, however, this equality is exact.
\begin{figure}
\includegraphics[clip=true,width=0.5\textwidth]{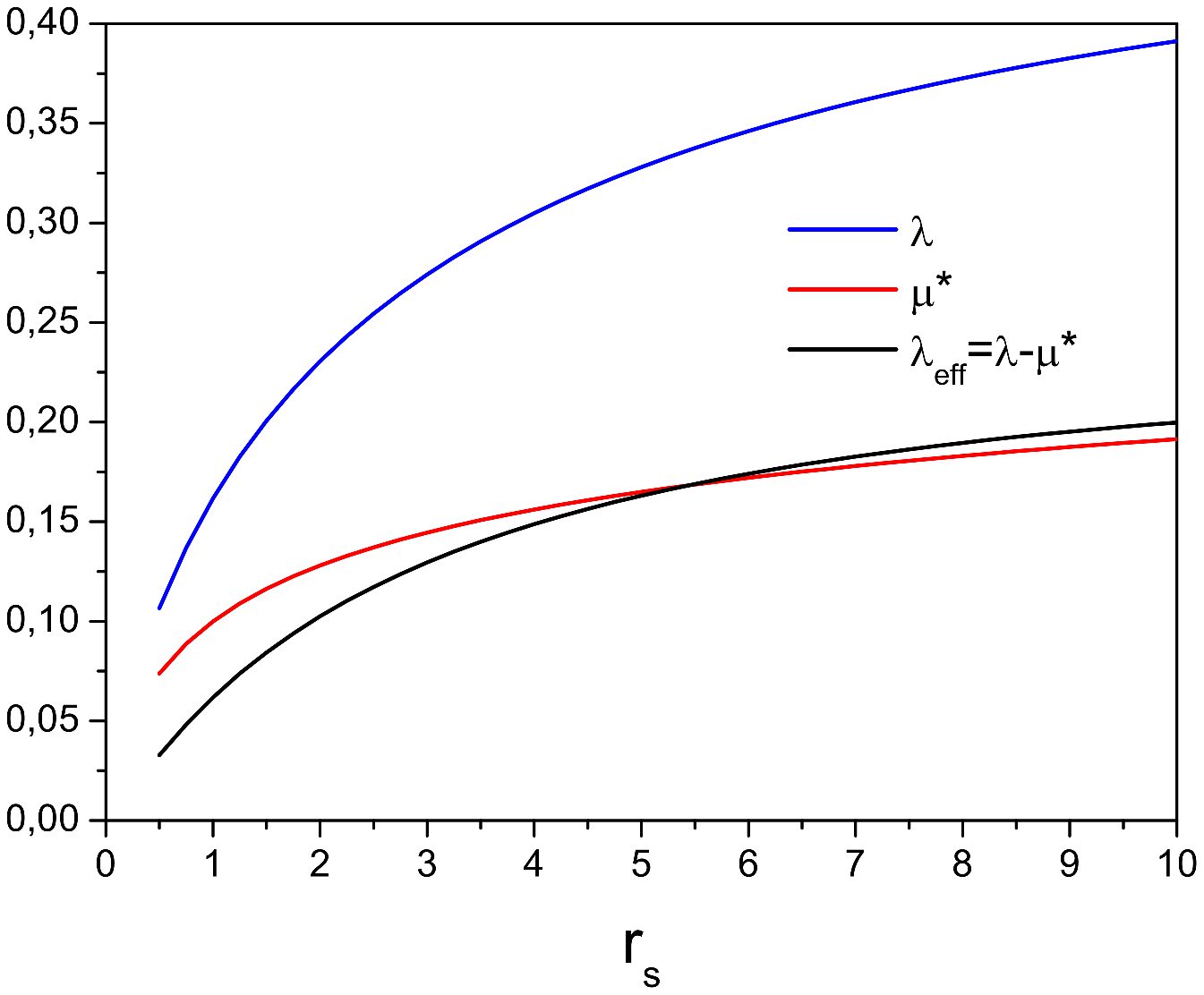}
\caption{The coupling constants $\lambda=\mu$ and the Coulomb pseudopotential
$\mu^{*}$ in the jellium model as functions of $r_s$, compared with the 
effective pairing constant $\lambda_{\rm eff}$.}
\label{lambda_mu}
\end{figure}
The Coulomb pseudopotential, which determines the repulsion between electrons 
in a Cooper pair, $\mu^{*}$, is given by the familiar expression containing the
Tolmachev logarithm \cite{DG}:
\begin{equation}
\mu^{\star}=\frac{\mu}{1+\mu\ln\frac{E_F}{\omega_0}}.
\label{mustar}
\end{equation}
Using the explicit expressions for $\mu(r_s)=\lambda(r_s)$, we obtain
the dependences $\mu^*(r_s)$ and $\lambda_{\rm eff}(r_s)=\lambda(r_s)-\mu^*(r_s)$,
where $\lambda_{\rm eff}$ is the effective pairing constant determining $T_c$
in BCS theory. The dependences of all these constants on $r_s$ for the jellium
model are shown in Fig. \ref{lambda_mu} \cite{VdM,FPS}.
Using these parameters, it is easy to calculate the dependence $T_c(r_s)$, for
example with the well-known McMillan formula \cite{McM}:
\begin{equation}
T_c=\frac{\omega_0}{1.45}\exp\left[-\frac{1.04(1+\lambda)}
{\lambda-\mu^*(1+0.62\lambda)}\right].
\label{McM}
\end{equation}
The result is shown by the green curve in Fig. \ref{Tc(rs)}. The appearance of
a dependence with a characteristic maximum becomes obvious simply by inspecting
the calculated dependences of the interaction constants and the frequency
$\omega_0$ on $r_s$. Surprisingly, the maximum value of $T_c$ is only about
25 mK (at $r_s\sim7.75$), despite the large value of $\omega_0$.
This contradicts the optimistic expectations of \cite{GK,GK1,K1,A1,A2}.
The explanation is very simple: the effective coupling between electrons in a
Cooper pair in the jellium model is very weak, so that $\lambda_{\rm eff}$ only
slightly exceeds 0.1 for all realistic values of $r_s$, as is clearly seen
in Fig. \ref{lambda_mu}. Below we present the results of a numerical solution
of the KMK integral equation (\ref{KMK_eq}), which refine the dependence
$T_c(r_s)$ in the jellium model \cite{Sad_26}.
Figure \ref{Tc(rs)} shows the results obtained for the standard jellium model
with the dielectric function $\varepsilon(q,\omega)$ given by expression
(\ref{jell_eps}) within the RPA. As expected, we again obtain
a typical dependence on $r_s$ with a maximum (red squares). The maximum
value of $T_c$ increases only slightly, reaching
$T_c\approx0.051$ K at $r_s=9.0$.
The maximum value of $T_c$ is orders of magnitude lower than that found
in the calculations of \cite{VdM}. This is because in that work the dynamically
screened Coulomb interaction was substituted directly into the
integral equation for the gap in BCS theory. This approach had already been
criticized in \cite{KMK}, which was specifically devoted to deriving the
correct integral equation for $T_c$ in the case of a screened
Coulomb interaction of general form.
It is clear that our values of $T_c$ are substantially lower than
those obtained using the parameters of our model within standard
BCS theory \cite{FPS}, but are much closer to the results of calculations using
the McMillan formula.
The transition temperature calculated using the McMillan formula is always
suppressed compared with the BCS result because of mass-renormalization effects,
described by the factor $1+\lambda$ in the exponent in (\ref{McM}), which is
usually considered important in the strong-coupling regime. In the present case,
however, this is most likely related to the nontrivial energy dependence of the
eigenfunctions of the integral equation (\ref{KMK_eq}) \cite{Sad_26}.
The KMK formalism is based from the outset on the weak-coupling approximation
and does not include mass-renormalization effects due to the electron interaction.
Within the RPA, this renormalization is rather small and is described
by the Gell-Mann--Brueckner formula \cite{GMB}:
\begin{equation}
\frac{m^*}{m}\approx 1+ 0.083 r_s (\ln r_s + 0.203).
\label{GMB}
\end{equation}
It is straightforward to perform KMK calculations including this mass
renormalization.
The corresponding results are shown by the blue triangles in
Fig. \ref{Tc(rs)}. As in the McMillan formula, this effect
leads to a certain reduction of $T_c$; its maximum value becomes
approximately 40 mK.
Strictly speaking, all expressions obtained within the RPA for the jellium model
are valid only in the weak interelectron-interaction limit of a strongly compressed
electron gas\footnote{It is well known that the dimensionless interaction constant
in an electron gas is of the order of $r_s$.} when $r_s<1$.
The study of strong correlations in the electron gas has a long
history. Indeed, this was one of the first areas of application of
quantum-field-theoretical methods in condensed-matter theory in the second half
of the 1950s.
Among the many models (approximations) used to describe
correlation effects in the electron gas, we adopt for our estimates the simplest
generalization of the RPA, described by the so-called Hubbard correction, which
accounts for static local-field effects and approximately describes the exchange--
correlation hole formed around each electron, suppressing
screening effects at short distances \cite{Hubb}. It is usually believed that
the Hubbard correction extends the applicability of the RPA to $r_s\sim3$--5.
The form factor accounting for local correlations was chosen by Hubbard as follows:
\begin{equation}
G_H(q)=\frac12\frac{q^2}{q^2+k_F^2}.
\label{GH}
\end{equation}
The required limiting behavior then follows:
\begin{equation}
G_H(q)\rightarrow 0,\quad q\ll k_F,
\qquad
G_H(q)\rightarrow \frac12,\quad q\gg k_F.
\end{equation}
and the dielectric function takes the form:
\begin{equation}
\varepsilon_H(q,\omega)
=1+\frac{k_{TF}^2}{q^2}
\left[1-G_H(q)\right]
-\frac{\omega_0^2}{\omega^2}.
\end{equation}
where the denominator determining the screening is
\begin{equation}
D_H(q)=q^2+k_{TF}^2\left[1-G_H(q)\right].
\label{DH}
\end{equation}
Accordingly, the spectrum of the collective mode is modified:
\begin{equation}
\Omega_H(q)=\omega_0\frac{q}{\sqrt{D_H(q)}}.
\label{OH}
\end{equation}
The repulsive contribution to the kernel is now
\begin{equation}
K_C^{(H)}
=N(0)\left<\frac{4\pi}{D_H(q)}\right>_{FS}.
\end{equation}
Similarly, the attractive contribution is described by
\begin{equation}
K_{\rm att}^{(H)}
=-4\pi N(0)
\left<
\frac{\Omega_H(q)}
{D_H(q)\left[
\Omega_H(q)+|\xi|+|\xi'|
\right]}
\right>_{FS}.
\label{KH}
\end{equation}
\begin{figure}
\includegraphics[clip=true,width=0.52\textwidth]{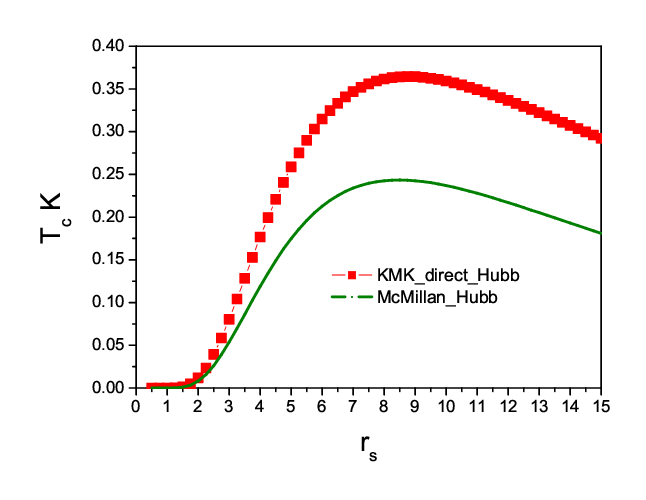}
\caption{Superconducting transition temperature $T_c$ in the jellium model
as a function of $r_s$, including the Hubbard local-field correction.
Red squares: direct solution of the KMK integral equation;
green line: McMillan-formula result for $T_c$ with $\lambda=\mu$,
increased by the Hubbard correction.}
\label{Tc(rs)_Hubb}
\end{figure}
Physically, local-field corrections act in two opposite ways.
First, they reduce the efficiency of screening
by reducing the denominator of the dielectric function.
Second, they suppress Coulomb scattering at large momentum transfers through
the formation of an exchange-correlation hole around each electron.
Since the superconducting instability arises from a delicate
balance between repulsive and attractive contributions, a relatively small
local-field correction can produce rather large changes in the
transition temperature.
Our results, shown in Fig. \ref{Tc(rs)_Hubb}, demonstrate that
$T_c$ increases severalfold compared with the RPA results.
For comparison, the same figure also shows the values of $T_c$ calculated
using the McMillan formula (\ref{McM}), with $\lambda=\mu$ recalculated
to include the Hubbard correction. It is clear that $T_c$ increases severalfold,
but its maximum value remains below 1 K.

\subsection{Eliashberg Equations in the Jellium Model}

It is well known that the principal working tool for studying
superconductors with an electron--phonon pairing mechanism is
Eliashberg theory \cite{Elias-1,Elias-2,McM}.
It is based on a system of equations for the normal
and anomalous Green's functions of a superconductor.
An excellent exposition of methods for analyzing the Eliashberg equations and
their applications can be found in \cite{All,Kres,VIK}.
In the recent work \cite{VdMRad}, the Eliashberg formalism was applied to a
detailed study of superconductivity in the jellium model. Below we summarize the
main results obtained there.
In the Nambu formalism, the electron Green's function of a superconductor is
written in the standard form ($\hat\sigma_i$ are Pauli matrices) \cite{VIK}:
\begin{equation}
\hat G^{-1}(i\omega_n,{\bf p})=i\omega_n\hat 1 - \varepsilon_{\bf p}\hat\sigma_z
-\hat\Sigma(i\omega_n,{\bf p})
\label{G_Nambu_Mat}
\end{equation}
where $\varepsilon_{\bf p}$ is the electron spectrum measured from the Fermi level,
and the matrix self-energy is represented as:
\begin{equation}
\hat \Sigma(i\omega_n,{\bf p})=(1-Z(i\omega_n))i\omega_n\hat 1+Z(i\omega_n)
\Delta(i\omega_n)\hat\sigma_x
\label{Sigma_Nambu_Mat}
\end{equation}
Here a number of simplifying assumptions are introduced, such as the independence
of the renormalization factor $Z(i\omega_n)$ and the gap function
$\Delta(i\omega_n)$ of momentum \cite{VIK}. Accordingly, the matrix Green's
function is:
\begin{equation}
\hat G(i\omega_n,{\bf p})=
\frac{Z(i\omega_n)i\omega_n\hat 1+\varepsilon_{\bf p}
\hat\sigma_z+Z(i\omega_n)\Delta(i\omega_n)\hat\sigma_x}
{Z^2(i\omega_n)(i\omega_n)^2-Z^2(i\omega_n)\Delta^2(i\omega_n)
-\varepsilon^2_{\bf p}}
\label{G_Nambu_Mats}
\end{equation}
which determines the superconducting properties of the model.

The self-energy part (\ref{Sigma_Nambu_Mat}) for the jellium model is written as:
\begin{widetext}
\begin{equation}
\hat\Sigma(i\omega_n,{\bf p})=-T\sum_m\sum_{\bf p'}V(i\omega_n-
i\omega_m,{\bf p-p'})\hat\sigma_z\hat G(i\omega_m,{\bf p'})\hat\sigma_z
\label{SE_Nambu_phon}
\end{equation}
\end{widetext}
where the interaction $V(i\omega_n-i\omega_m,{\bf p-p'})$ is taken to be
the dynamically screened interaction of the jellium model (\ref{Coul_scr}),
with the dielectric function (\ref{jell_eps}) expressed in terms of Matsubara
frequencies. Unlike the standard formulation of Eliashberg theory, this
interaction replaces the phonon Green's function multiplied by the square of
the electron--phonon coupling constant in the conventional theory.
As in the usual Eliashberg theory, we assume a self-consistent
summation of all diagrams without crossing interaction lines, which now
represent the dynamically screened Coulomb interaction (\ref{Coul_scr}).
The self-energy part $\hat{\Sigma}$ contains an off-diagonal contribution
$\Sigma_{12}$, which is nonzero in the superconducting state.
All diagrams with crossed interaction lines are neglected;
this amounts to neglecting vertex corrections, which are small
in the adiabatic parameter $\sqrt{m/m_p}\ll 1$, as follows from Migdal's theorem
\cite{Mig}, which is also valid in this model. The Hartree contribution is
neglected, since in the jellium model it reduces to a constant that renormalizes
the chemical potential $\mu$. We thus obtain:
\begin{widetext}
\begin{equation}
\hat{\Sigma}({\bf k},i\omega_n)
= -  T \sum_{i \omega_m} \int \frac{d^3p}{(2\pi)^3}\,
V_{\rm eff} ({\bf k} - {\bf p}, i\omega_n - i \omega_m)
\hat{\sigma}_z \hat{G}({\bf p},i\omega_m) \hat{\sigma}_z e^{i \omega_m 0^+},
\label{Eq:SelfEnergy}
\end{equation}
\end{widetext}
where the interaction is given by Eq. (\ref{Coul_scr}), and the factor
$e^{i\omega_m0^+}$ ensures convergence of the sum over fermionic
Matsubara frequencies $i\omega_m$. The electron density is determined from
\begin{equation}
n =2 T\sum_{i\omega_n}\int\frac{d^3k}{(2\pi)^3}G({\bf k},i\omega_n)
e^{i\omega_n0^+}.
\label{Eq:ElectronicDensity}
\end{equation}
We consider only the case of $s$-wave pairing, since it usually
gives the maximum value of $T_c$.
In this case, the self-energy is spherically symmetric,
i.e., $\hat{\Sigma}({\bf k},i\omega_n)=\hat{\Sigma}(k,i\omega_n)$.
The angular integration can then be performed
and the result can be written as
\begin{widetext}
\begin{equation}
\hat{\Sigma}(k, i\omega_n) = - T \sum_{i \omega_m} \int_0^\infty
\frac{dp\,p^2}{4\pi^2}\,
V_{\rm{eff}}(k,p,i\omega_n - i \omega_m)
\hat{\sigma}_z \hat{G}(p,i\omega_m) \hat{\sigma}_z e^{i \omega_m 0^+}.
\label{Eq:EliashbergEquation}
\end{equation}
where
\begin{equation}
V_{\rm{eff}}(k,p,i\omega_m) =
\frac{2\pi e^2}{kp} \frac{\omega_m^2}{\omega_m^2 + \omega_0^2}
\ln \left[ \frac{(k+p)^2 (\omega_m^2 + \omega_0^2) + k_{TF}^2 \omega_m^2}
{(k-p)^2 (\omega_m^2 + \omega_0^2) + k_{TF}^2 \omega_m^2} \right],
\label{Eq:AngleIntegrated}
\end{equation}
\end{widetext}
Solving Eq. (\ref{Eq:EliashbergEquation}) requires integration over the
magnitude of the momentum and summation over Matsubara frequencies.
This was done numerically in \cite{VdMRad}.
\begin{figure}
\includegraphics[clip=true,width=0.5\textwidth]{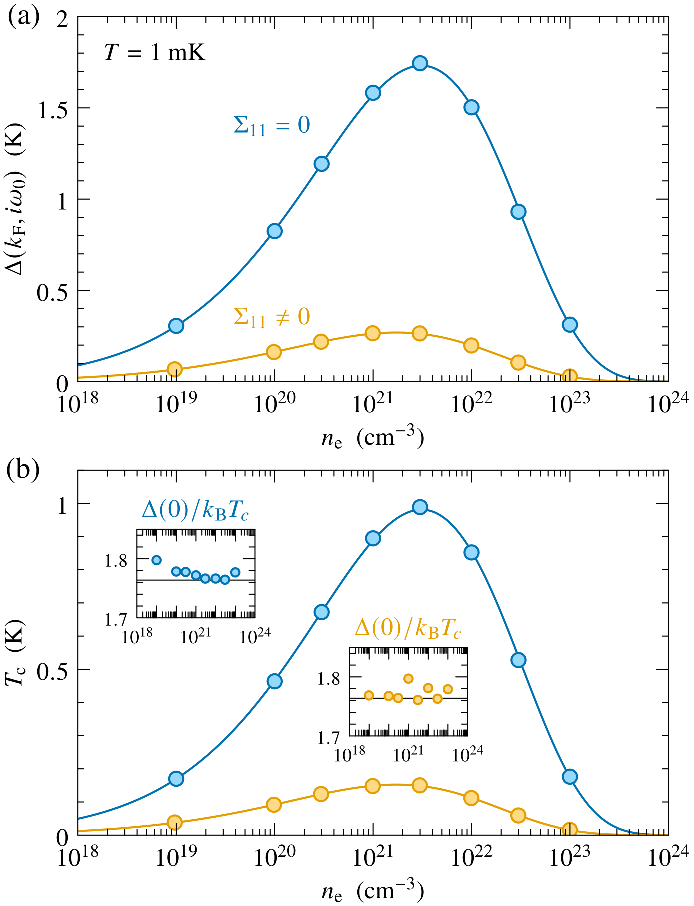}
\caption{Superconducting gap at $T=0$ (a) and superconducting transition
temperature $T_c$ (b) in the jellium model as functions of $r_s$, obtained
by solving the Eliashberg equations \cite{VdMRad}. Blue symbols: without
electron mass renormalization; orange symbols: with mass renormalization.
The insets show the ratio of the gap to $T_c$ compared with BCS theory.
}
\label{VdM_Delta}
\end{figure}
\begin{figure}
\includegraphics[clip=true,width=0.5\textwidth]{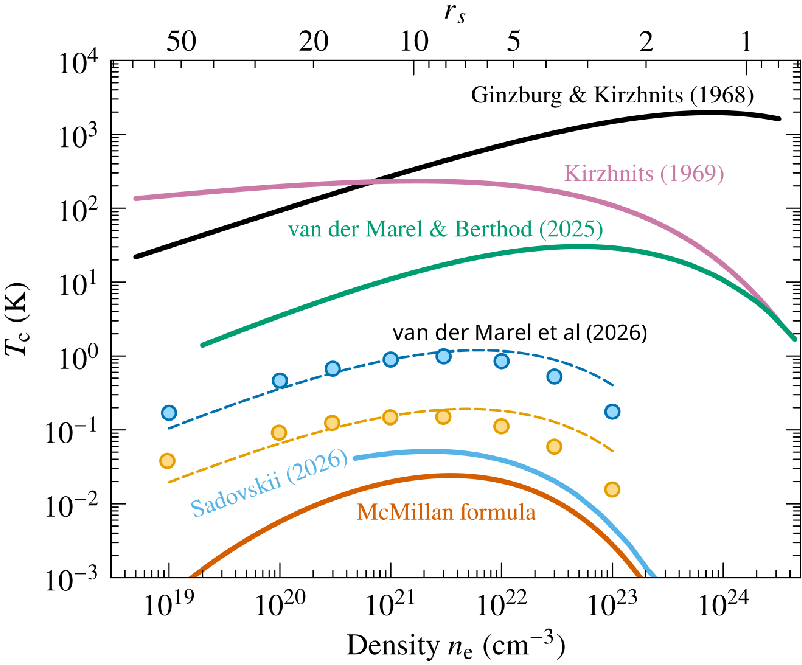}
\caption{Superconducting transition temperature $T_c$ in the jellium model
as a function of $r_s$, obtained by different authors using different
approximations \cite{VdMRad}.}
\label{VdM_comp}
\end{figure}
Figure \ref{VdM_Delta} shows the results of \cite{VdMRad} for
the superconducting gap at zero temperature and the value of $T_c$ as
functions of $r_s$. It is clear that $T_c$ never exceeds approximately 1 K,
and the results obtained within the Eliashberg formalism are close enough to
results obtained within the KMK formalism \cite{Sad_26}.
The difference between these  results is not surprising in view of the
substantial differences between these approaches and the well-known extreme
sensitivity of $T_c$ to small changes in the parameters of the theory.
The data in Fig. \ref{VdM_Delta} show that the ratio of the zero-temperature gap
to the critical temperature is $\Delta_0/T_c\approx1.76$,
in agreement with the classical BCS result.
This is quite natural, since the jellium model is always in the weak-coupling
regime.
Figure \ref{VdM_comp} compares the results of different authors
for $T_c$ in the jellium model, obtained using different approximations and
approaches. One may hope that the enormous spread in the values of $T_c$ has
finally been reduced to relatively small difference between the results of
\cite{Sad_26,VdMRad}.

What do these results imply for the problem of high-temperature superconductivity
in metallic hydrogen? If we recall that in metallic hydrogen, which
may be produced at very high pressures, one should expect values of
$r_s\sim1$, then the corresponding transition temperature, according to the
jellium-model results presented above, is negligible and practically equal to
zero. Of course, the jellium model is a substantial simplification: it treats hydrogen
as a gas (liquid) of electrons and protons, neglecting crystal-structure effects,
which are important above all for the phonon spectrum.
The jellium model has only one ``phonon'' branch, whereas a solid has at least three.
At the same time, the jellium model is genuinely ab initio and can be solved from
beginning to end within well-established theoretical approximations, which cannot
be said of the numerous modern works applying Eliashberg theory to real systems.
Microscopic analysis of jellium model allows us to study in detail formation of
superconducting state in a system of interacting electrons and ions.
Not accidentally in Ref. \cite{VdMRad} it was called ``drosophila'' for the
studies of electron -- phonon pairing mechanism.


\section{From Jellium to Lattice: Simple Model}

Real hydrogen, and hydrogen-rich compounds, differ from jellium in their
crystal structure, and {\em ab initio} calculations for metallic hydrogen give
values of $T_c$ ranging from nearly zero to several hundred kelvin depending on
the structure and the method \cite{Max,McMC11,TCM21,LiZ}.

Below we consider a simplified ``lattice--jellium'' model with static
screening of electron--ion interaction as in usual jellium, but with
protons forming  a crystalline lattce.
Phonon spectrum now has three branches with different polarizations and
electron--phonon matrix elements contain terms corresponding to umklapp
scatterings.

\subsection{Electrons and Lattice Dynamics}

Again we use atomic units, $\hbar=e=m=1$. Let protons occupy the sites
of a Bravais lattice with one ion per primitive cell of volume 
$\Om=4\pi\rs^3/3$; 
the electron density $n=1/\Om$ is that of one electron per proton.
The electrons screen the Coulomb interaction in the static Lindhard (RPA)
approximation,
\begin{equation}
\varepsilon(k)=1+\frac{\kTF^2}{k^2}F\!\left(\frac{k}{2\kF}\right),\quad
F(x)=\frac12+\frac{1-x^2}{4x}\ln\left|\frac{1+x}{1-x}\right|.
\label{eq:eps}
\end{equation}
The effective interaction between two ions, and the screened potential of an 
ion acting on an electron, are then
\begin{equation}
w(k)=\frac{4\pi}{k^2\varepsilon(k)}=\frac{4\pi}{k^2}+w_{\rm el}(k),\quad
w_{\rm el}(k)=-\frac{4\pi}{k^2}\left(1-\frac{1}{\varepsilon(k)}\right).
\label{eq:w}
\end{equation}
This is the static, lattice analogue of the jellium interaction following from 
Eq.~(\ref{jell_eps}). We use the Lindhard function and not the Thomas--Fermi
limit $F\to1$ because the latter makes certain lattice sums diverging at large
wave vectors. For the Fermi-surface Coulomb coupling the two give practically
the same results. We emphasize the approximations: the ion potential is the
bare Coulomb potential screened in linear response (no ion core, no nonlinear
screening), and the electrons are free (we neglect Bragg gaps in the electronic
bands). For the fcc lattice the Fermi sphere lies inside the first Brillouin zone,
$\kF/(|\bG_{111}|/2)=0.90$, and the nearly-free-electron gap
$2|w(G_{111})|/\Om$ is $12\%$, $17\%$ and $22\%$ of $E_F$ at
$\rs=0.7$, $1.0$ and $1.3$, so the free-electron treatment worsens with
decreasing density.

In the adiabatic approximation the harmonic force constants follow from the
second-order energy of the ion displacements.  Let the ions interact through a
pair potential $w(\bR)$, with the ion positions $\bR+\bm u_{\bR}$ in the
displaced crystal. To second order in the displacements the interaction
energy is
\begin{equation}
E_2=\frac14\sum_{\bR\neq\bR'}\left(u_{\bR}-u_{\bR'}\right)_\alpha
\left(u_{\bR}-u_{\bR'}\right)_\beta\,
\partial_\alpha\partial_\beta w(\bR-\bR').
\end{equation}
Taking a plane-wave displacement, $\bm u_{\bR}=\bm e\,e^{i\bq\cdot\bR}$ 
we obtain with the force-constant matrix
\begin{equation}
\Phi_{\alpha\beta}(\bq)=\sum_{\bR\neq0}\left(1-\cos\bq\!\cdot\!\bR\right)
\partial_\alpha\partial_\beta w(\bR).
\label{eq:A-Phi-real}
\end{equation}
Here we introduced the general ion mass $M\gg m$, for hydrogen we
have to take $M=m_p$ (proton mass).
Because the lattice is a Bravais lattice with inversion symmetry, $\Phi(\bq)$
is a real symmetric $3\times3$ matrix, and the factor $(1-\cos\bq\!\cdot\!\bR)$
guarantees the acoustic sum rule $\Phi(\bq\to0)\to0$.

After direct calculations with the effective interaction $w$ one finds (per ion)
the force-constant matrix
\begin{equation}
\Phi_{\alpha\beta}({\bf q})=n\sum_{\bf G}\left[Q_\alpha Q_\beta\,w(Q)-
G_\alpha G_\beta\,w(G)\right],
\quad {\bf Q}={\bf q}+{\bf G},
\label{eq:Phi}
\end{equation}
where the phonon frequencies $\omega_{{\bf q} s}$ and polarization vectors
$e_{{\bf q} s}$ are determined by the equation of motion
\begin{equation}
\Phi({\bf q})\,\bm e_{{\bf q} s}=M\omega_{{\bf q} s}^2\,\bm e_{{\bf q} s}.
\label{eq:motion}
\end{equation}
Equation~(\ref{eq:Phi}) satisfies the exact acoustic sum rule,
$\Phi({\bf q}\to0)\to0$.
If only the $\bG=0$ term is kept, the longitudinal frequency is
\begin{equation}
\omega^2_{{\bf q} L}=\frac{4\pi n}{M\,\varepsilon(q)},
\label{BS}
\end{equation}
which is the Bohm--Staver result \cite{BS51}, for Thomas--Fermi screening
we obtain the usual jellium dispersion (\ref{spectr_collect}).

We split interaction in two terms as in (\ref{eq:w}).
The first part gives the standard Ewald force constant matrix of a point-charge
lattice in a uniform neutralizing background \cite{Zim} which we denote
$\Phi^{\rm Ew}_{\alpha\beta}(\bq)$.
The second part
\begin{equation}
\Phi^{\rm el}_{\alpha\beta}(\bq)=n\sum_{\bG}
\left[Q_\alpha Q_\beta\,w_{\rm el}(Q)-G_\alpha G_\beta\,w_{\rm el}(G)\right],
\label{eq:Phiel}
\end{equation}
is fast converging with the use of the Lindhard function.
The total force-constant matrix is $\Phi=\Phi^{\rm Ew}+\Phi^{\rm el}$.
The $\bG$ sums in Eq.~(\ref{eq:Phiel}) were cut at $|\bG|=12\kF$; comparing
cutoffs of $14\kF$ and $30\kF$ in the fcc dispersion at $\rs=1.3$ gives
frequency differences of $1\%$ or less.

Now we can use an exact sum rule valid for every Bravais lattice and
every $\bq\neq0$,
\begin{equation}
\mathrm{Tr}\,\Phi^{\rm Ew}(\bq)=4\pi n=M\omega_p^2,
\label{eq:sumrule}
\end{equation}
i.e.\ the squared frequencies of the three branches of the bare Coulomb crystal
add up to the squared ion plasma frequency $\omega_p^2=4\pi n/M$.

Adding the electronic part  
$\Phi^{\rm el}_{\alpha\beta}$ given by (\ref{eq:Phiel}),
taking the trace and averaging over the Brillouin zone using
\begin{equation}
\langle\sum_{\bG}f(\bq+\bG)\rangle_{\rm BZ}=\Om\int d^3Q\,f(Q)/(2\pi)^3,
\end{equation}
we obtain
\begin{equation}
\left\langle\mathrm{Tr}\,\Phi\right\rangle_{\rm BZ}=4\pi n
+\frac{1}{2\pi^2}\int_0^\infty\!Q^4\,w_{\rm el}(Q)\,dQ
-S_{\rm lat}
\label{eq:trace}
\end{equation}
with the lattice sum
\begin{equation}
S_{\rm lat}=n\sum_{\bG\neq0}G^2\,w_{\rm el}(G).
\label{eq:S}
\end{equation}
All of the lattice dependence of the averaged dynamics is in $S_{\rm lat}$.
It is an absolutely convergent sum over reciprocal-lattice shells.

Since $M\omega_{\bq s}^2$ are the eigenvalues of the $3\times3$ matrix
$\Phi(\bq)$ of Eqs.~(\ref{eq:Phi}), (\ref{eq:motion}), their sum is its trace,
$\sum_sM\omega_{\bq s}^2=\mathrm{Tr}\,\Phi(\bq)$, and no diagonalization
is needed. Averaging over the zone we obtain
\begin{equation}
\langle\omega^2\rangle=\frac{\langle\mathrm{Tr}\,
\Phi\rangle_{\rm BZ}}{3M}\equiv\omega_E^2.
\label{eq:omE}
\end{equation}
which gives the exact second moment of the phonon spectrum, i.e.\ the rms
frequency.

\subsection{Coupling constant and transition temperature}

An electron scattered from $\bk$ to $\bk+\bQ$, $\bQ=\bq+\bG$, by the phonon
$(\bq,s)$ has the matrix element
\begin{equation}
g=-i(\bQ\!\cdot\!\bm e_{\bq s})w(Q)/(\Om\sqrt{2M\omega_{\bq s}}).
\end{equation}
For free electrons the double Fermi-surface integral is
\begin{equation}
\int d^3k\,\delta(\epsilon_{\bk})\delta(\epsilon_{\bk+\bQ})/(2\pi)^3
=\theta(2\kF-Q)/(4\pi^2Q),
\end{equation}
and with the density of states $N(0)=\Om\kF/2\pi^2$ per spin the mode coupling
constant is
\begin{equation}
\lambda_{\bq s}=\frac{1}{2\kF\,\Om^2\,M\omega_{\bq s}^2}
\sum_{\bG}\theta(2\kF-Q)\,Q\,(\hat{\bQ}\!\cdot\!\bm e_{\bq s})^2\,w^2(Q),
\label{eq:lamqs}
\end{equation}
with $\lambda=N_q^{-1}\sum_{\bq s}\lambda_{\bq s}$. Replacing the spectrum by
the single frequency $\omE$ makes the sum over polarizations
$\sum_s(\hat{\bQ}\!\cdot\!\bm e_s)^2=1$ and turns the zone average of the sum
over $\bG$ into an integral over the Fermi-surface region, we get
\begin{equation}
\lambda_E=\frac{1}{2\kF\,\Om\,M\omE^2}\,\frac{1}{2\pi^2}\int_0^{2\kF}Q^3\,w^2(Q)\,dQ.
\label{eq:lamE}
\end{equation}
Equations~(\ref{eq:trace}), (\ref{eq:omE}) and (\ref{eq:lamE}) form the
closed-form model: two integrals and one lattice sum. 

Using now Einstein mode of phonon spectrum with frequency $\omE$ we can estimate
transition temperature from Allen -- Dynes expression \cite{AD}.

Table~\ref{tab:E}  give the results for fcc.
The rms phonon frequency falls from $1.6\times10^4$~K at
$\rs=0.5$ to $2.4\times10^3$~K at $\rs=1.3$, and the coupling constant rises
from $0.37$ to $1.42$, i.e.\ from $3.4$ to $7.3$ times the jellium value
$\lambda=\mu$. Transition $T_c$ temperature has a broad plateau of about
$235$--$262$~K for $\rs\ge0.9$, against $10^{-7}$--$10^{-5}$~K in jellium at
the same densities.

\begin{table}[t]
\caption{Parameters for the fcc lattice:
$\omE$ is the rms phonon frequency (\ref{eq:omE}),
$\lambda_E$ the coupling (\ref{eq:lamE}), $\mu^*$ the Coulomb pseudopotential,
$T_c$ lattice, and $T_c^{\rm jell}$ for the jellium model
\cite{Sad_26}.}
\label{tab:E}
\begin{ruledtabular}
\begin{tabular}{cccccc}
$\rs$ &  $\omE$ (K) & $\lambda_E$ & $\mu$ & $T_c$ (K) & $T_c^{\rm jell}$ (K)\\
\hline
0.5 &  15900 & 0.37 & 0.109 & 87  & $3\times10^{-14}$\\
0.7 &  8630  & 0.54 & 0.135 & 175 & $6\times10^{-10}$\\
0.9 &  5310  & 0.75 & 0.157 & 235 & $1\times10^{-7}$\\
1.0 &  4280  & 0.88 & 0.168 & 251 & $6\times10^{-7}$\\
1.1 &  3500  & 1.03 & 0.177 & 260 & $3\times10^{-6}$\\
1.2 &  2880  & 1.20 & 0.186 & (262) & $8\times10^{-6}$\\
1.3 &  2390  & 1.42 & 0.195 & (258) & $2\times10^{-5}$\\
\end{tabular}
\end{ruledtabular}
\end{table}

Table~\ref{tab:lat} compares different lattices. The bare Coulomb term $4\pi n$ is
common to all of them, so that they differ only through $S_{\rm lat}$.
For the close-packed lattices the difference is minute: the rms frequencies of
fcc and bcc agree to better than $0.3\%$ and the couplings to $0.5\%$.
The simple cubic lattice has a rms frequency larger by $5$--$16\%$ and a
coupling smaller by $9$--$26\%$.

\begin{table}[t]
\caption{Lattice dependence.}
\label{tab:lat}
\begin{ruledtabular}
\begin{tabular}{cccccc}
$\rs$ & lattice & $\langle\mathrm{Tr}\Phi\rangle$ & $\omE$ (K) & $\lambda_E$ & $T_c$ (K)\\
\hline
0.7 & fcc & 4.1195 & 8635 & 0.539 & 175\\
    & bcc & 4.1126 & 8628 & 0.540 & 176\\
    & sc  & 4.5412 & 9067 & 0.489 & 132\\
1.0 & fcc & 1.0137 & 4284 & 0.878 & 251\\
    & bcc & 1.0109 & 4278 & 0.880 & 252\\
    & sc  & 1.2095 & 4679 & 0.736 & 193\\
1.3 & fcc & 0.3155 & 2390 & 1.416 & 258\\
    & bcc & 0.3141 & 2384 & 1.423 & 259\\
    & sc  & 0.4252 & 2774 & 1.051 & 208\\
\end{tabular}
\end{ruledtabular}
\end{table}

This simple analysis clearly demonstrates that the appearance of the crystal
lattice may drastically change simple predictions of the simple jellium model.
In a free-electron model with the jellium electron screening but with protons on
a fcc lattice, the electron--phonon coupling is several times larger than the
jellium value $\lambda=\mu$
and we get $T_c$ of the order of $10^2$~K at $\rs\approx0.5$--$1.3$, against
$\lesssim3\times10^{-6}$~K in jellium.

The physical reason for this enhancement is apparently due to unklapp scattering
by phonons, which is taken into account in our model. We have seen above that 
the  neglect of finite $\bG$ terms leads to the usual jellium spectrum 
(\ref{BS}),  corresponding to the  weak coupling \cite{Sad_26}.

The simple ``lattice--jellium'' model considered here apparently provides a good 
description of average characteristics of the phonon spectrum. But there are
also some serious shortcomings -- it is unable to describe inevitable instabilities
of phonon spectrum of metallic hydrogen, appearing in the region of 
$r_s>$1.3-2.0, where it transforms into the usual molecular form. To study
these instabilities we have to perform full calculations of phonon dispersions.


\section{The Electron--Phonon Mechanism and Maximum Attainable Value of $T_c$}

\subsection{Is There an Upper Bound on the Electron--Phonon Coupling Constant?}

The pessimistic estimates of $T_c$ in metallic hydrogen obtained above
are quite understandable, since, as we have seen, this model is always in the
weak-coupling regime. The electron--phonon ``coupling'' constant in this model is
$\lambda=\mu$, which was regarded in \cite{AndCoh} as an upper bound on this
constant. In this sense, therefore, the results of the calculations presented
above do confirm the pessimistic estimates of that work.
crystal drastically change these simple predictions. More so, it has been known
for a long time \cite{K2,KDM} that there is, generally speaking, no such
upper bound on $\lambda$. Accordingly, rather large values of $\lambda$ are often
observed in real systems; this is true of hydrides as well \cite{Sad_OFN}.
As is well known, hydrides have rather complex structures in which the sublattice
of metallic hydrogen is embedded in a supporting ``cage'' of
other elements, making them very different from the jellium model.
The role of the host-element ``cage'' in hydrides should not be
understood merely in terms of mechanical stabilization of a hydrogen
sublattice. The host atoms can modify the electronic structure, the equilibrium
H--H distances, and the vibrational spectrum simultaneously. Chemical
precompression may bring hydrogen atoms into a regime in which hydrogen-derived
bands become broad and metallic, while hybridization between hydrogen states
and orbitals of the host atoms can create additional electronic states near
the Fermi level. The corresponding changes in the electronic density of states
and in the electron--ion matrix elements can substantially affect the
electron--phonon coupling.
The vibrational contribution is equally important. The host atoms
participate in collective normal modes, alter the force constants acting on
the hydrogen sublattice, and can mix hydrogen-dominated vibrations with
lower-frequency modes involving heavier atoms. Consequently, the relevant
pairing interaction need not be associated with an isolated set of hydrogen
vibrations. It is determined by the full spectrum of coupled host--hydrogen
modes and by their respective electron--phonon matrix elements. In this
sense, the ``cage'' is an active component of the superconducting system,
rather than a passive cage surrounding an otherwise independent metallic
hydrogen subsystem.

At the same time, the jellium model is genuinely ``first-principles'' in the sense
that it considers only the fundamental Coulomb interaction, whereas all modern
theories of electron--phonon interaction in solids are, in a sense, an ``extension''
of the picture based on the true (Coulomb) interactions of electrons with ions.
The physical phonon spectrum in a metal, treated as a system of ions and
electrons, is usually understood as the spectrum calculated in the adiabatic
approximation \cite{BK}. Such a spectrum is only weakly renormalized by
nonadiabatic effects, which are small in the parameter $\sqrt{m/M}\ll1$
\cite{BK,Geilik}. In this respect it differs radically from the ``bare'' phonon
spectrum in simple models such as the Fr\"ohlich model \cite{Frol}, which is
strongly renormalized by the electron--phonon interaction. The physical meaning
of the ``bare'' phonon spectrum in this model
remains somewhat unclear, unlike that of the phonon spectrum calculated
in the adiabatic approximation.
In any case, it cannot be determined from experiment.
The same can therefore be said of the parameters of the electron--
phonon interaction. Attempts to construct a consistent theory of
the electron--phonon interaction on the basis of the physical (adiabatic)
phonon spectrum have been made repeatedly \cite{Geilik}, but have not been
particularly successful. A rather detailed discussion of the current state of
these questions can be found in the review \cite{Maks}.
In brief, the prescription for practical calculations \cite{Sad_OFN} is
to identify the phonon spectrum renormalized in the Fr\"ohlich model with
the physical (adiabatic) phonon spectrum, which is not subject to
further renormalization and should be taken either from adiabatic calculations
or from experiment. This is usually the viewpoint adopted when
calculating superconductivity within Eliashberg theory.
Let us consider this situation in somewhat greater detail. In the simplest model
with a single Einstein phonon of frequency $\Omega_0$, which is a reasonable
approximation for real optical phonons, the Fr\"ohlich-type models
in the simplest RPA approximation (for the electrons) readily yield
the well-known result for the phonon spectrum renormalized
by the interaction with electrons \cite{Sad_OFN,Frol}:
\begin{equation}
\Omega^2=\Omega_0^2[1-2\lambda_0],
\label{phn_spc_ein}
\end{equation}
where
\begin{equation}
\lambda_0=\frac{2g_0^2 N(0)}{\Omega_0}
\label{dims_lam}
\end{equation}
is the ``bare'' dimensionless electron--phonon coupling constant. Here $g_0$ is
the (dimensional) Fr\"ohlich electron--phonon coupling constant (from the
Fr\"ohlich Hamiltonian), and $N(0)$ is the density of states at the Fermi level.
At first sight, result (\ref{phn_spc_ein}) seems to imply a lattice instability
(a negative squared frequency!) for $\lambda_0>1/2$, imposing a corresponding
upper bound on the dimensionless electron--phonon coupling constant. However,
as was already pointed out by Fr\"ohlich himself \cite{Frol}, this is not the
case. The physical (observable) phonon spectrum is determined precisely by the
renormalized frequency (\ref{phn_spc_ein}). We can therefore immediately
introduce the renormalized coupling constant as follows \cite{Sad_OFN}:
\begin{equation}
\lambda=\frac{2g_0^2 N(0)}{\Omega_0} \left(\frac{\Omega_0}{\Omega}\right)^2
=\frac{\lambda_0}{1-2\lambda_0}
\label{dimepsc_ein}
\end{equation}
which increases monotonically as $\lambda_0\to1/2$, while remaining finite
throughout the range $\lambda_0<1/2$. The expression for the renormalized
coupling constant can be inverted and written as:
\begin{equation}
\lambda_0=\frac{\lambda}{1+2\lambda}
\label{gbare}
\end{equation}
thereby expressing the unphysical ``bare'' electron--phonon coupling constant
$\lambda_0$ in terms of ``the true'' physical coupling constant $\lambda$.
Using this expression in the equation for the renormalized phonon spectrum
(\ref{phn_spc_ein}), we can rewrite it as:
\begin{equation}
\Omega^{2}=\Omega_0^2\left[1-\frac{2\lambda}{1+2\lambda}\right]
=\Omega_0^2\frac{1}{1+2\lambda}
\label{phn_spc_dressed}
\end{equation}
from which it is clear that in this representation no instability of the
spectrum (lattice) occurs; instead, as $\lambda$ increases, the spectrum is
gradually ``softened'' due to the strengthening of the electron--phonon interaction.
Although all the formulas above were obtained within the simplest RPA
approximation, practically equivalent results are obtained using
more sophisticated modern approaches, such as DMFT \cite{Sad_OFN}.
In this case, practically no restrictions arise on the magnitude of the
physical (renormalized) coupling constant $\lambda$, and
Eliashberg theory remains applicable even for very large values
(limited only by Migdal's theorem).
It is important to distinguish the conclusion of this simple model
from a general statement about lattice stability. The reparametrization
above shows that the apparent threshold $\lambda_0=1/2$ is not, by itself,
a universal upper bound on the physical coupling $\lambda$. It does not
prove that every real crystal remains stable at arbitrarily large coupling.
In a material, sufficiently strong coupling can lead to structural
transitions, charge-density-wave order, competing electronic phases,
or polaronic effects. The stability question must therefore be addressed
using the physical phonon spectrum and the relevant competing degrees
of freedom of the particular material.
We emphasize that the conclusion about instability of the metallic phase for
$\lambda_0>1/2$ follows from purely model approaches (the Fr\"ohlich model),
expressed in terms of the ``bare'' (unphysical) parameters of these models,
such as $\lambda_0$ and $\Omega_0$, which, as has repeatedly been noted in the
literature, are rather poorly defined physically.
If, nevertheless, one assigns a microscopic meaning to the Fr\"ohlich Hamiltonian,
the situation described above is also quite clear. If initially $\lambda_0>1/2$,
the system is indeed unstable and must be treated differently
(for example, by taking polaron formation into account). But as long as
$\lambda_0<1/2$, the metal remains stable, although the renormalized (physical)
electron--phonon coupling constant can be very large.

\subsection{An Instability of the Electronic Specific Heat?}

In a recent work \cite{AY}, a possible restriction on the magnitude of $\lambda$
was suggested in connection with a certain instability in the electronic
contribution to the specific heat, found by Yuzbashyan and Altshuler \cite{YA}
within conventional Eliashberg theory. It was shown that the electronic
contribution to the specific heat in Eliashberg theory becomes negative for
$\lambda>\lambda_\star$ over some temperature interval, which, in the authors'
view, would imply thermodynamic instability of the electron--phonon system.
For the Einstein model, the value $\lambda_\star=3.69$ was obtained, while for
the Debye model of the phonon spectrum, $\lambda_\star=4.72$.
This would impose corresponding restrictions on the superconducting transition
temperature $T_c$, as discussed in those works. In particular,
for the Einstein phonon spectrum, an estimate of the upper bound was obtained:
$T_c\approx0.35\Omega_0$.
However, the authors of \cite{SBC} showed by direct calculations that in
Eliashberg theory the \emph{total} specific heat remains positive for all
values of the model parameters, at least as long as the
adiabatic approximation (Migdal's theorem) remains valid, i.e., as long as
$\lambda < E_F/\Omega_0$. Their argument is as follows.
The free energy of the system in Eliashberg theory is given by \cite{SBC}:
\begin{equation}
F=F_{\rm free}+\frac{T}{2}\sum_{m\bf k}\log[-D^{-1}({\bf k},i\omega_m)],
\label{FreeEn}
\end{equation}
where $F_{\rm free}$ is the free energy of free electrons, while
$D({\bf k},i\omega_m)$ is the renormalized phonon Green's function in the
Matsubara representation, obtained in an approximation analogous to that
discussed above in connection with the Fr\"ohlich instability.
The electron--phonon interaction enters here only through this ``dressed''
Green's function.
After detailed calculations, explicit expressions were obtained for $F$ and
the total electron and phonon specific heat, $C_{\rm ep}(T)=-T d^2F/dT^2$
\cite{SBC}.
Here we give only the limiting expressions for $C_{\rm ep}(T)$ in the
Einstein-phonon model. In our notation, for $2\pi T\ll\Omega$ (with $\Omega$
given by (\ref{phn_spc_ein})), we have:
\begin{equation}
C_{ep}=\frac{2\pi^2}{3}N(0)T
\left(1+\frac{\lambda_0}{1-2\lambda_0}\right)
=\frac{2\pi^2}{3}N(0)T(1+\lambda),
\label{C_low_T}
\end{equation}
which gives the standard low-temperature specific heat, including the
renormalization of the electron mass due to the interaction with phonons:
$m^{\star}=m(1+\lambda)$.
At high temperatures, when $2\pi T\gg\Omega$, we have:
\begin{equation}
C_{\rm ep}=\frac{2\pi^2}{3}N(0)
\left(T+\frac{6E_F}{\pi^2}
-\frac{3}{\pi^2}\lambda_0\frac{\Omega_0^2}{T}\right)
\label{C_high_T}
\end{equation}
The first term here is the usual contribution from free electrons,
while the second gives the contribution from free phonons with an effective
frequency that has been \emph{renormalized} by the interaction with electrons.
The third term represents the contribution from the electron--phonon
interaction. If the middle term is omitted, the specific heat
becomes negative at temperatures below
$T\approx0.39\sqrt{\lambda_0}\Omega_0
=0.39\sqrt{\lambda}\Omega$, which exceed the superconducting transition
temperature in the very-strong-coupling limit (to be discussed below).
However, including the middle term in the total specific heat
$C_{\rm ep}(T)$ ensures that the specific heat never becomes
negative, so the system remains stable.
The authors of \cite{YA} noted that the negative contribution from the third
term in (\ref{C_high_T}) indicates an instability of the normal state below
a certain temperature $T$, despite the positivity of the total specific heat
$C_{\rm ep}(T)$, since free phonons are not coupled to electrons and the electronic
subsystem can be regarded as independent. However, both positive
and negative contributions to the specific heat arise here from contributions
to the free energy
$\frac{T}{2}\sum_{m\bf k}\log[-D^{-1}({\bf k},i\omega_m)]$,
and therefore must be treated on an equal footing. Thus the electron--
phonon interaction produces a negative contribution to $C_{\rm ep}(T)$
and, at the same time, a positive contribution that is much
\emph{larger in magnitude} and independent of temperature.
Detailed numerical calculations of the specific heat over a wide temperature
range and for various model parameters, carried out in \cite{SBC}, showed that
the specific heat always remains positive. In our view, this demonstrates that
the proposed negative-electronic-specific-heat criterion does not, by itself,
establish a thermodynamic instability of the complete interacting electron--phonon
system. The electronic and phononic contributions cannot be treated as
independent thermodynamic subsystems when they are coupled.
The situation became somewhat more complicated after the work
\cite{AYP}, where, using a standard approach based on kinetic
equations, it was shown that at large values of the electron--phonon coupling
constant, thermodynamic equilibrium between electrons and phonons is violated.
It was argued that the negative electronic contribution to the specific heat is
itself a sufficient condition for this instability,
which leads to the emergence of a temperature difference between electrons and
phonons.

A more recent analysis of Ref. \cite{Berg} revisits this
issue by retaining non-Markovian effects in the electronic kinetics.
Their treatment is based on the Kadanoff--Baym equations and a quasiclassical
description of the coupled electron--phonon system. Within the spatially
uniform and rotationally symmetric sector analyzed in that work, the
instability found in the Markovian kinetic approximation is absent.
The authors trace the apparent Markovian instability to a mode at large
imaginary frequency, outside the regime in which the gradient expansion
underlying the Markovian kinetic equation is controlled. Thus, the result
does not establish an unrestricted stability theorem for all possible
spatially nonuniform or symmetry-breaking perturbations, but it does show
that the Markovian instability cannot be taken as a general consequence
of strong electron--phonon coupling. These dynamical results
are conceptually distinct from the equilibrium positivity of the total
specific heat: they concern the relaxation spectrum and the validity of
kinetic approximations, not a direct thermodynamic upper bound on $T_c$.

Thus, the available results do not establish a universal theoretical
restriction on the magnitude of the electron--phonon coupling constant
in metals. They do, however, leave open important material-dependent
questions concerning structural stability, competing ordered phases,
and the range of validity of the approximations used in strong-coupling
Eliashberg theory.

\subsection{Bounds on $T_c$ in the Very-Strong-Coupling Limit}

Since there appear to be no obvious general restrictions on the magnitude
of the electron--phonon coupling constant, our main interest, from the viewpoint
of achieving genuinely high values of $T_c$, lies in the very-strong-coupling
regime, $\lambda>1$, which we consider below.

The very-strong-coupling limit of Eliashberg theory was first considered in
the remarkable work of Allen and Dynes \cite{AD} many years ago.
Restrictions on the magnitude of $T_c$ in the very-strong-coupling limit can
readily be obtained from a general analysis of the linearized Eliashberg
equations, from which one easily derives the inequality \cite{AD}, which, for
the simplest Einstein spectrum, takes the form \cite{Sad_OFN}:
\begin{equation}
1>\lambda\frac{\Omega^2_0}{(2\pi T)^2+\Omega_0^2}
\label{AD_in}
\end{equation}
Here $T=T_c$, and we obtain an estimate
of $T_c$ {\em from below}:
\begin{equation}
T_c>\frac{1}{2\pi}\sqrt{\lambda-1}\Omega_0
\label{TcAD}
\end{equation}
which, for $\lambda\gg1$, gives
\begin{equation}
T_c>\frac{1}{2\pi}\sqrt{\lambda}\Omega_0\approx 0.16\sqrt{\lambda}\Omega_0
\label{TcA_D}
\end{equation}
For a discrete set of Einstein phonons, this inequality is generalized as
\cite{Sad_OFN}:
\begin{equation}
1>\sum_i\lambda_i\frac{\Omega_i^2}{(2\pi T)^2+\Omega_i^2}
\label{ADIneqdiskr}
\end{equation}
which, in the very-strong-coupling limit $2\pi T\gg\Omega_i$, immediately gives
the natural generalization:
\begin{equation}
T_c > \frac{1}{2\pi}\sqrt{\lambda\langle\Omega^2\rangle}
\label{Tc_Al_Dy}
\end{equation}
where the phonon-frequency square averaged over the spectrum has been introduced.
The complete numerical analysis performed in \cite{AD} gives, for the exact
asymptotic behavior of $T_c$ in the very-strong-coupling limit, an expression
of the form (\ref{Tc_Al_Dy}), with $1/(2\pi)\approx0.16$ replaced by 0.18.
Clearly, even the simplest solution (\ref{TcAD}) is quite sufficient for
qualitative estimates of $T_c$ in the very-strong-coupling limit.
Following the discovery of superconductivity in hydrides at temperatures approaching
room temperature, the question of the maximum value of $T_c$ that can be achieved
through the electron--phonon mechanism of Cooper pairing has become
more pressing than ever.
In the very-strong-coupling limit, $\lambda\gg1$, the Eliashberg equations yield
an expression for $T_c$ that in fact follows from the inequalities
derived above:
\begin{equation}
T_c\approx 0.18\sqrt{\lambda\langle\Omega^2\rangle}
\label{AD_asymp}
\end{equation}
At first sight, this seems to imply that there are simply no restrictions on
the magnitude of $T_c$, so that, in principle, very high values of $T_c$ can
also be obtained with the electron--phonon pairing mechanism in the
very-strong-coupling limit.
The only remaining limit that seems more or less obvious is related to
the range of applicability of the adiabatic approximation, which is usually
regarded as the foundation of Eliashberg theory. In fact, however, this
viewpoint is rather naive. For example, in the Einstein-phonon model considered
above, we simply have $\langle\Omega^2\rangle^{1/2}=\Omega$,
where $\Omega$ should be understood as the renormalized phonon frequency.
Then (\ref{AD_asymp}) reduces to:
\begin{equation}
T_c=0.18\sqrt{\lambda}\Omega
\label{ADyn}
\end{equation}
so that, for $\lambda\gg1$, it would seem possible in principle to obtain even
$T_c>\Omega$. However, if we now recall the renormalization of the phonon
spectrum, then, taking (\ref{phn_spc_dressed}) into account, we immediately
obtain from (\ref{ADyn}):
\begin{equation}
T_c=0.18\sqrt{\lambda}\Omega=0.18\Omega_0\sqrt\frac{\lambda}{1+2\lambda}
\label{ADynes}
\end{equation}
which, for $\lambda\gg1$, tends to $T_c^{\rm max}\approx0.13\Omega_0$,
because of the substantial softening of the phonon spectrum.
At the same time, as noted above, the physical meaning of the ``bare'' frequency
$\Omega_0$ in a metal is rather poorly defined; in particular, it cannot be
determined experimentally.

In \cite{Kiv}, a semiempirical restriction
on the value of $T_c$ in conventional (electron--phonon) superconductors was
proposed, which can be written in a very simple form:
\begin{equation}
k_BT_c\leq A_{\rm max}\Theta_D=A_{\rm max}\hbar\Omega_D
\label{Kiv_Scal}
\end{equation}
where $A_{\rm max}\approx0.10$, and $\Theta_D=\hbar\Omega_D$ is the Debye
temperature, which can be determined, for example, from standard specific-heat
measurements. This inequality correlates reasonably well with $T_c^{\rm max}$
obtained above in the limit $\lambda\to\infty$ from (\ref{ADynes}), if one
identifies $\Omega_0$ with $\Omega_D$.

When using formulas such as (\ref{AD_asymp}) and (\ref{ADyn}), one should remember
that the parameters $\lambda$ and $\langle\Omega^2\rangle$ in Eliashberg theory
are not independent, a fact that has been known for quite a long time
\cite{Grk-Krs,WPick,Sad_OFN}.
The connection between $\lambda$ and $\langle\Omega^2\rangle$ is clearly
expressed in the well-known McMillan formula for $\lambda$ \cite{McM,VIK,Sad_OFN}:
\begin{equation}
\lambda=\frac{N(0)\langle I^2\rangle}{M\langle\Omega^2\rangle}
\label{McM_form}
\end{equation}
where $M$ is the ion mass, $N(0)$ is the density of states at the Fermi level,
and we have introduced the Fermi-surface-averaged matrix element of the gradient
of the electron--ion potential:
\begin{equation}
\langle I^2\rangle=
\langle |\langle {\bf p}|\nabla V_{ei}({\bf r})|{\bf p'}\rangle|^2\rangle_{FS}
\label{grV2}
\end{equation}
Expression (\ref{McM_form}) provides a very useful representation of
the coupling constant $\lambda$, routinely used in the literature and in
practical calculations \cite{WPick}.
If we use expression (\ref{McM_form}) in (\ref{AD_asymp}), we immediately obtain:
\begin{equation}
T_c^{\star}=0.18\sqrt{\frac{N(0)\langle I^2\rangle}{M}}
\label{AD_McM}
\end{equation}
so that both $\lambda$ and $\langle\Omega^2\rangle$ disappear from the expression
for $T_c^\star$, which is now expressed simply in terms of the
Fermi-surface-averaged matrix element of the gradient of the electron--ion
potential, the ion mass, and the density of electronic states at the Fermi level.
A drawback of this formula is a certain loss of physical transparency because
it contains none of the parameters normally used to characterize $T_c$.
As noted above, all the parameters entering this expression are relatively easy
to calculate in first-principles calculations of $T_c$ for specific materials
(compounds) \cite{WPick}. We emphasize that the value of $T_c^\star$, defined in
(\ref{AD_McM}) and calculated for a particular
material, is not directly related to the actual value of $T_c$; rather, it
defines the upper bound on $T_c$ that could be reached in the limit
of sufficiently strong electron--phonon coupling. Below we give elementary
qualitative estimates of this quantity \cite{Sad_24}.
Let us consider a three-dimensional metal with a cubic unit cell
of side $a$ and one conduction electron per atom. Then
\begin{equation}
N(0)=\frac{mp_F}{2\pi^2\hbar^3}a^3
\label{DOS}
\end{equation}
where $p_F\sim\hbar/a$ is the Fermi momentum and $m$ is the mass of a free (band)
electron. The electron--ion interaction potential (for a singly charged ion,
with $e$ the electron charge) is:
\begin{equation}
V_{ei}\sim\frac{e^2}{a}\sim e^2p_F/\hbar
\label{Vei}
\end{equation}
and its gradient can be estimated as:
\begin{equation}
\nabla V_{ei}\sim\frac{e^2}{a^2}\sim e^2p_F^2/\hbar^2
\label{gradV}
\end{equation}
From this we obtain the simplest estimate (\ref{grV2}):
\begin{equation}
I^2\sim \left(\frac{e^2}{a^2}\right)^2\sim (e^2p_F^2/\hbar^2)^2
\label{mxel}
\end{equation}
Here various numerical factors of order unity have been omitted. Thus,
in the free-electron model, the estimate of $T_c^\star$ from (\ref{AD_McM})
takes the form:
\begin{equation}
T_c^{\star}\sim 0.2\sqrt{\frac{m}{M}}\frac{e^2}{\hbar v_F}E_F
\label{Tstar}
\end{equation}
where $E_F=p_F^2/2m$ is the Fermi energy and $v_F=p_F/m$ is the electron
velocity at the Fermi surface. The quantity $e^2/(\hbar v_F)$, as is well known,
plays the role of a dimensionless Coulomb-interaction parameter; in typical
metals it is of order unity or larger. The factor $\sqrt{m/M}$ determines the
isotope effect.
Let us now again measure lengths in units of the Bohr radius $a_B$, introducing
the dimensionless parameter $r_s$ through
$a^3=\frac{4\pi}{3}(r_sa_B)^3$.
We then have:
\begin{equation}
a\sim r_sa_B=r_s\frac{\hbar^2}{me^2}=r_s\frac{\hbar}{mc\alpha}
\label{a_b}
\end{equation}
where $\alpha=e^2/\hbar c$ is the fine-structure constant.
Accordingly, the Fermi momentum can be written as:
\begin{equation}
p_F\sim\frac{\hbar}{r_sa_B}=\frac{me^2}{\hbar r_s}
=\frac{mc}{\hbar r_s}\alpha
\label{PFer}
\end{equation}
Then $T_c^\star$ in (\ref{AD_McM}) can be rewritten as:
\begin{equation}
T_c^{\star}\sim\frac{0.2}{r_s}\sqrt{\frac{m}{M}}\alpha^2mc^2
=\frac{0.2}{r_s}\sqrt{\frac{m}{M}}\frac{me^4}{\hbar^2}
=\frac{0.2}{r_s}\sqrt{\frac{m}{M}}{\rm Ry}
\label{Tc_star}
\end{equation}
where ${\rm Ry}=me^4/\hbar^2\approx13.6$ eV is the Rydberg energy.
The same combination of fundamental (atomic) constants
was proposed in \cite{Trach}, on entirely different grounds,
as an upper bound on the superconducting transition temperature. However,
our expression contains an additional factor $r_s^{-1}$, which necessarily
reflects the specific properties of the material under consideration (the density
of conduction electrons), so that $T_c^\star$ is by no means universal.

Interestingly, practically the same estimate is obtained formally if one
substitutes the jellium-model parameters into (\ref{ADyn}): expression
(\ref{ion_plasma}) for $\Omega$ and expression (\ref{mu_coef}) in place of
$\lambda=\mu$. Of course, this is not justified, since the coupling in the
jellium model, as we have seen, is very weak; nevertheless, it correctly
reflects the scale of $T_c$ in the very-strong-coupling regime, expressed in
terms of fundamental constants: if the coupling in the jellium model were strong,
$T_c$ would reach values of this order. Unfortunately, this is not the case: the
electron charge is too small, and so is
the fine-structure constant, which plays the role of the dimensionless
Coulomb-interaction constant.
As already noted above, strictly speaking, the quantity $T_c^\star$ is unrelated
to the actual superconducting transition temperature $T_c$.
Nevertheless, expressions (\ref{Tstar}) and (\ref{Tc_star}) may be useful for
estimating the ``potential capabilities'' of a given material in terms of achieving
high transition temperatures under conditions of very strong electron--phonon
coupling. For example, for metallic
hydrogen, $M$ is the proton mass, so that
$\sqrt{m/m_p}\sim0.023$, and
for $r_s=1$ we obtain the estimate $T_c^\star\sim650$ K.
This estimate is in reasonable agreement with the value $T_c=600$ K obtained
in \cite{Max} by solving the Eliashberg equations for an fcc lattice of
metallic hydrogen at $r_s=1$, taking into account the phonon-spectrum softening
calculated in that work, which leads to the very-strong-coupling regime
($\lambda=6.1$). At the same time, as we have seen above, an exact analysis
of $T_c$ in the jellium model for metallic hydrogen gives a value that is many
orders of magnitude (!) smaller.

The quantity $T_c^\star$ (\ref{AD_McM}) can be confronted with first-principles
data for real hydrides. In the strong-coupling limit the relevant combination is
$\sum_j\eta_j/M_j$, where $\eta_j=N_j(0)\langle I_j^2\rangle$ is the
Hopfield parameter of the $j$-th atomic species \cite{Hopf,GG}. In hydrides the
phonon spectrum splits into low-frequency modes of the heavy atoms and
high-frequency hydrogen modes, which makes an atom-resolved analysis possible
\cite{PKMP,QGP}. Quan, Ghosh and Pickett \cite{QGP} obtained $\eta_{\rm H}$ from
DFT calculations for H$_3$S, CaH$_6$, MgH$_6$, LaH$_{10}$ and YH$_{10}$.
Using their values of $\eta_{\rm H}$ and $M_{\rm H}=1.008$ a.m.u., Eq.\ (\ref{AD_McM})
takes the numerical form
\begin{equation}
T_c^\star\approx 135\ {\rm K}\,
\left[\frac{\eta_{\rm H}\,({\rm eV/{\textup\AA}^2})}{M_{\rm H}\,({\rm a.m.u.})}\right]^{1/2}.
\label{Tstar_num}
\end{equation}
The contribution of the heavy atoms, $\eta_X/M_X$, changes $T_c^\star$ by less
than 2\%, and we neglect it. The results are collected in Table~\ref{tab:Tstar},
together with the transition temperatures $T_c^{\rm calc}$ obtained in
Ref.~\cite{QGP} from the Allen--Dynes formula for the same compounds
(hydrogen contribution only).

\begin{table}
\caption{Hopfield parameter of hydrogen $\eta_{\rm H}$ from DFT calculations of
Ref.~\cite{QGP}, the corresponding $T_c^\star$ (\ref{Tstar_num}), the
Allen--Dynes transition temperature $T_c^{\rm calc}$ calculated in the same work,
and their ratio, for several pressures $P$.
}
\label{tab:Tstar}
\begin{ruledtabular}
\begin{tabular}{lccccc}
 & $P$ & $\eta_{\rm H}$ & $T_c^\star$ & $T_c^{\rm calc}$ & $T_c^{\rm calc}/T_c^\star$\\
 & (GPa) & (eV/\AA$^2$) & (K) & (K) & \\
\hline
H$_3$S     & 220 & 10.1 & 428 & 222 & 0.52\\
           & 250 & 10.7 & 440 & 211 & 0.48\\
           & 280 & 10.7 & 440 & 189 & 0.43\\
CaH$_6$    & 150 & 6.7  & 348 & 204 & 0.59\\
           & 200 & 7.7  & 373 & 193 & 0.52\\
           & 250 & 8.2  & 385 & 180 & 0.47\\
           & 300 & 8.8  & 399 & 172 & 0.43\\
MgH$_6$    & 300 & 13.5 & 494 & 280 & 0.57\\
           & 400 & 14.8 & 517 & 268 & 0.52\\
LaH$_{10}$ & 250 & 8.9  & 401 & 217 & 0.54\\
           & 300 & 9.2  & 408 & 199 & 0.49\\
YH$_{10}$  & 300 & 13.4 & 492 & 270 & 0.55\\
           & 400 & 14.2 & 507 & 248 & 0.49\\
\end{tabular}
\end{ruledtabular}
\end{table}

Several conclusions follow from Table~\ref{tab:Tstar}.
First, in all cases $T_c^{\rm calc}/T_c^\star=0.43$--$0.59$: $T_c^\star$ exceeds the
calculated $T_c$ by a factor of about two, so that it provides a reasonable
upper scale of the transition temperature. This is natural, because the
hydrogen coupling constants in these compounds, $\lambda_{\rm H}\approx1.3$--2.2
\cite{QGP}, are still far from the very-strong-coupling limit $\lambda\gg1$ in which
(\ref{AD_asymp}) becomes exact. For the experimental values $T_c=203$ K
for H$_3$S \cite{H3S} and $T_c=250$--260 K for LaH$_{10}$ \cite{DrLa,Som} we
obtain, with the lowest-pressure values of $\eta_{\rm H}$ in the table, the ratios
$\approx0.47$ and $\approx0.62$--0.65, respectively (the pressures of the
experiments are lower than those of the calculations, so these numbers
are only indicative).
Second, $T_c^\star$ reproduces the ordering of the compounds: for the
lowest pressures in the table the correlation coefficient between $T_c^\star$ and
$T_c^{\rm calc}$ is about 0.96, with MgH$_6$ and YH$_{10}$ at the top and CaH$_6$
at the bottom. It was noted in \cite{QGP} that the compounds with the highest $T_c$
are distinguished precisely by large $\eta_{\rm H}$, i.e. by the matrix element
of the electron--ion interaction. Third, $T_c^\star$ does not describe the
dependence of $T_c$ on pressure within a given compound: $\eta_{\rm H}$ grows
slowly with pressure (by about 30\% for CaH$_6$ between 150 and 300 GPa), and
$T_c^\star$ grows with it, whereas $T_c^{\rm calc}$ decreases due to the hardening
of the phonon spectrum, i.e. due to the decrease of $\lambda_{\rm H}$. In
other words, $T_c^\star$ characterizes the potential of a material, and
the realized fraction of it is determined by $\lambda$.

These estimates should be treated with caution. 
The values of $\eta_{\rm H}$ depend appreciably on the
method of calculation: the Gaspari--Gy\"orffy (rigid muffin-tin) estimates
for H$_3$S \cite{PKMP} give about 1.5 eV/\AA$^2$ per hydrogen atom, which, if
summed over the three H atoms, corresponds to $T_c^\star\approx280$ K instead of
430 K. Finally, all the results of \cite{QGP} were obtained in the harmonic
approximation, which neglects the strong anharmonicity of hydrides, and for
a limited set of compounds. A systematic comparison of $T_c^\star$ with
experiment, in particular for LaSc$_2$H$_{24}$ \cite{RT,LaSc2H24}, would require
calculated values of $\eta_{\rm H}$ for these systems.

The high transition temperatures in hydrogen-rich compounds also
raise a more specific question: what is the physical role of the elements
other than hydrogen? It is tempting to regard these elements simply as
providing chemical precompression, thereby stabilizing dense hydrogen
structures at experimentally accessible pressures. This picture is
incomplete. The host atoms can participate actively in the formation of
the electronic states near the Fermi level and in the vibrational modes
that determine the electron--phonon interaction.
In particular, chemical precompression changes the hydrogen--hydrogen
distances and can modify the bonding within the hydrogen sublattice.
Hybridization between hydrogen-derived states and orbitals of the host
atoms can also reconstruct the bands near the Fermi energy. At the same
time, the host atoms contribute to the lattice dynamics and can modify
both the phonon spectrum and the electron--phonon matrix elements.
Consequently, the pairing interaction in a real hydride need not be
identified with that of a system consisting of hydrogen alone. The
electronic and vibrational degrees of freedom of the hydrogen and host
sublattices are coupled, and this coupling can be essential for the
resulting superconducting properties.

A particularly interesting example is the recently discovered
LaSc$_2$H$_{24}$ system we mentioned above.
The theoretical analysis of this compound
emphasizes the active role of scandium in both the electronic and
structural properties. Sc-related distortions can modify selected
hydrogen--hydrogen bonds, while hybridization between Sc and H states
contributes to the electronic structure near the Fermi level. The
resulting bands have been discussed in terms of bonding states involving
Sc and H orbitals, with an analogy to aspects of the electronic structure
of MgB$_2$. Such a reconstruction can connect hydrogen-derived states
with more spatially extended Sc--H states and may influence the
anisotropy of the superconducting gap \cite{LaSc2H24}.

This example should not, however, be taken as evidence for a
universal microscopic mechanism shared by all high-$T_c$ hydrides.
The detailed role of the host element is material dependent and must be
established from the electronic structure, lattice dynamics, and
electron--phonon coupling of each compound. The broader lesson is that
the very-strong-coupling regime in hydrides may depend crucially on
multicomponent effects that are absent from the simplest model of
metallic hydrogen.

\section{Conclusions}

To conclude, let us briefly summarize our discussion. The analysis and consistent
solution of the problem of the superconducting transition temperature in the
simplest jellium model, in which only the true Coulomb interaction is operative,
when applied to metallic hydrogen (electrons plus protons), leads to extremely
low values of $T_c$ (negligible at reasonable densities), with virtually no
hope of substantially increasing it within this model.

Situation changes drastically after the introduction o a crystal lattice and can lead to significant growth of
pairing constant and transition temperature.

This indicates that in real metallic hydrides, where transition temperatures
close to room temperature have been achieved experimentally, their crystal
structure plays the decisive role, most likely through a ``cage'' of other
atoms (ions) that holds the hydrogen sublattice in place and creates conditions
for sufficiently strong coupling of the electrons forming Cooper pairs.
How this strong coupling arises in these systems remains to be understood.
The ``cage'' should not, however, be regarded as merely a mechanical
constraint on the hydrogen atoms. The host elements can modify the
electronic bands through orbital hybridization, change the distribution of
electronic states near the Fermi level, and participate in the collective
vibrational modes that couple to the electrons. Chemical precompression,
host--hydrogen bonding, structural distortions, and mode mixing can all
contribute to the resulting electron--phonon interaction. The microscopic
origin of strong coupling is therefore likely to be different in different
families of hydrides, and a satisfactory explanation must treat the
electronic and vibrational roles of the host sublattice on equal footing
with those of hydrogen.
No one doubts that in these systems the Cooper-pairing mechanism
is due to the electron--phonon interaction and can be described within
the standard Eliashberg formalism in the sufficiently strong-coupling regime.
In this sense, there has been a certain ``change of milestones'' in theory, and
the electron--phonon pairing mechanism has moved to center stage, somewhat
reducing interest in searches for anomalous nonphononic pairing mechanisms.
The main task is to search for hydrides in which high-temperature
superconductivity can be realized at sufficiently low pressures or even
under ambient conditions.
At the same time, our analysis shows that theory is still rather far from a
genuine (qualitative!) understanding of the reasons and conditions under which
strong coupling arises in hydrides. A theoretical understanding of these
questions is required,
going beyond the currently popular computational-physics approaches used
to solve the Eliashberg equations directly from first principles.
In particular, it would be important to develop a more transparent
physical description of how the host-element ``cage'' controls hydrogen
metallization, electronic hybridization, phonon softening, and the
momentum and frequency dependence of the electron--phonon interaction.
First-principles calculations provide indispensable quantitative information,
but a general understanding requires identifying the mechanisms that make
strong coupling possible and determining when those mechanisms remain
compatible with system stability.

It seems to me that precisely this kind of approach would have appealed most to
Vitaly Lazarevich Ginzburg, whose anniversary we are celebrating today.

\end{document}